\documentclass[fleqn,twocolumn,10pt]{wlscirep}
\usepackage{etoolbox}
\usepackage{xcolor}

\usepackage[T1]{fontenc}

\usepackage{amsmath}
\usepackage{amssymb}
\usepackage{graphicx}
\usepackage{times}

\usepackage{float}
\usepackage{booktabs}
\usepackage{placeins}

\usepackage{bm}
\usepackage[none]{hyphenat}
\usepackage{tabularx}
\usepackage{dcolumn}
\usepackage{mathtools}
\usepackage{hyperref}
\hypersetup{
    colorlinks=true,
    citecolor=orange,
    urlcolor=blue,
    linkcolor=blue,
    filecolor=magenta,
    urlcolor=cyan,
    breaklinks=false
}

\title{Phonon contributions to thermal rectification at lateral graphene/hexagonal boron nitride interfaces}

\author[1]{Arash Hassani}
\author[2]{Hossein Vahid~\thanks{Corresponding author: vahid@ipfdd.de}}
\author[1]{Ismaeil Abdolhosseini~Sarsari~\thanks{Corresponding author: abdolhosseini@iut.ac.ir}}
\author[3,4]{Alireza Qaiumzadeh}
\author[5,6]{Tapio Ala-Nissila}

\affil[1]{Department of Physics, Isfahan University of Technology, Isfahan, 84156-83111, Iran}

\affil[2]{Leibniz-Institut f\"ur Polymerforschung Dresden, Institut Theorie der Polymere, 01069 Dresden, Germany}

\affil[3]{State Key Laboratory of Advanced Technology for Materials Synthesis and Processing, Wuhan University of Technology, Wuhan, China}
\affil[4]{Center for Quantum Spintronics, Department of Physics, Norwegian University of Science and Technology, Trondheim, NO-7491, Norway}
\affil[5]{MSP Group, Department of Applied Physics, Aalto University, P.O. Box 15600, FI-00076 Aalto, Espoo, Finland}
\affil[6]{Interdisciplinary Center for Mathematical Modelling and Department of Mathematical Sciences, Loughborough University, Loughborough, Leicestershire LE11 3TU, UK}

\begin{abstract}
Lateral junctions between graphene (Gr) and hexagonal boron nitride (h-BN) are candidates for nanoscale thermal diodes. Earlier simulations attributed thermal rectification mainly to low-frequency out-of-plane phonons. How much in-plane phonons contribute remains unclear. We resolve the interface conductance by frequency and polarization using nonequilibrium molecular dynamics with a machine-learned potential trained on density functional theory data. At room temperature, classical simulations overestimate the heat capacity of high-frequency phonons. We account for this by reweighting the conductance spectra with Bose--Einstein occupations. At a mean bath temperature of 300~K and the largest temperature difference studied, the quantum-corrected interface conductance is 23--73\% higher for heat flow from h-BN to Gr than for the reverse direction. The corresponding classical range is 21--40\%.
The quantum correction strengthens rectification in the zigzag interfaces and weakens it in the armchair interfaces.
In-plane phonons supply about half of the quantum-corrected excess over the full spectrum, although their spectral overlap below 30~THz changes little on reversal. Out-of-plane phonons contribute to the excess almost exclusively below 10~THz. In a separate defect series, removing 40\% of the carbon atoms in one interfacial row of a zigzag C--N junction reduces interface rectification from about 60\% to 23\%. Replacing the same fraction with boron keeps rectification near the pristine value. Reversing heat flow changes the out-of-plane overlap by nearly the same amount in both cases. Spectral overlap alone therefore misses the in-plane contribution and cannot predict how strongly an interface rectifies. Our results give guidelines for thermal diode design based on h-BN--Gr interfaces.
\end{abstract}
\appto\theabstract{\par\smallskip\noindent\textbf{Keywords}\quad thermal rectification, graphene, hexagonal boron nitride, phonon polarization, interfacial thermal conductance, nonequilibrium molecular dynamics}

\begin{document}

\raggedbottom
\maketitle

\section{Introduction}
A thermal rectifier conducts heat more readily in one direction than in the other. It is a basic element of proposed phononic circuits, including thermal transistors and logic gates~\cite{li2006negative,wang2007thermal,li2012colloquium}. Rectification was predicted for nonlinear lattices~\cite{terraneo2002controlling,li2004thermal} and observed in nanoscale conductors such as mass-graded nanotubes~\cite{chang2006solid} and asymmetric suspended graphene~\cite{wang2017experimental,liu2019brief,xie2024brief}. In a diffusive conductor, it requires a thermal conductivity that depends on position and temperature in a nonseparable way~\cite{go2010condition}. One realization joins two materials whose conductivities change differently with temperature~\cite{dames2009solid,wehmeyer2017thermal}. The interface between them can also rectify heat if its conductance changes when the heat flow is reversed.

Lateral heterostructures of graphene and hexagonal boron nitride (h-BN) are natural candidates for such a junction (Fig.~\ref{Fig1}). Both sheets are $sp^2$-bonded honeycomb lattices, and their lattice constants nearly match. The heterostructures have been grown by chemical vapor deposition~\cite{ci2010atomic,kim2013synthesis,han2013continuous}, patterned regrowth~\cite{levendorf2012graphene,liu2013plane} and edge-templated epitaxy~\cite{sutter2012interface,liu2014heteroepitaxial}. They also form when one material is converted chemically into the other~\cite{gong2014direct,kim2015catalytic}. Microscopy has identified atomically zigzag interfaces~\cite{gao2013toward,drost2014electronic}.

Harmonic and molecular dynamics (MD) calculations give interface conductances of a few GW~m$^{-2}$~K$^{-1}$~\cite{jiang2011manipulation,hong2016thermal,lu2017thermal}. The conductance differs between zigzag and armchair interfaces~\cite{jiang2011manipulation} and is higher for C--N than for C--B bonds across the interface~\cite{ong2016controlling,liang2019interfacial,song2020effect}. In harmonic calculations, acoustic phonons carry most of the heat across the interface. Out-of-plane modes contribute mainly at low frequencies, whereas in-plane modes contribute over the whole spectrum~\cite{lu2017thermal}.

Most nonequilibrium molecular dynamics (NEMD) simulations find that heat flows more easily from h-BN to graphene than in the opposite direction~\cite{chen2016thermal,chen2018tunable,zhang2018interfacial,liang2019interfacial,song2020effect,zhuang2020interface,sun2022graphene}. Several studies calculated rectification from the heat current through the entire junction without a quantum correction for phonon occupations. They reported values ranging from a few percent~\cite{liang2019interfacial} to more than a hundred percent~\cite{chen2016thermal,chen2018tunable,zhuang2020interface}. A study of tilted graphene/h-BN grain boundaries applied a quantum correction to the interface conductance and found rectification below 20\%~\cite{dong2021heat}. One study of a lateral graphene/h-BN junction found that the interfacial resistance does not depend on the direction of heat flow~\cite{hong2016thermal}. The rectification ratio also changes with sample length~\cite{chen2016thermal,zhuang2020interface,sun2022graphene}, interface chirality~\cite{zhuang2020interface}, and composition~\cite{chen2018tunable,zhang2018interfacial}. In multilayer junctions, the rectification of the heat current also depends on the number of layers~\cite{liang2020multilayer}.

The rectification is usually attributed to the overlap of the vibrational spectra on the two sides of the interface~\cite{chen2016thermal,chen2018tunable,zhuang2020interface,sun2022graphene}. The out-of-plane spectra overlap more when h-BN is hot, mainly at low frequencies~\cite{chen2016thermal,chen2018tunable,sun2022graphene}. The in-plane spectra hardly change when the heat flow is reversed. Earlier simulations therefore attributed rectification mainly to low-frequency out-of-plane phonons~\cite{chen2016thermal,chen2018tunable,liang2019interfacial,sun2022graphene}. However, the overlap does not measure how much heat each frequency carries across the interface. In carbon/boron nitride nanotube junctions, out-of-plane phonons dominate the conductance, but low-frequency in-plane phonons dominate the rectification~\cite{dong2026polarized}. For lateral graphene/h-BN interfaces, it remains unclear how much each frequency and polarization contributes to the rectification. Designing thermal diodes from these junctions requires this information, as well as knowing which interfacial defects weaken the rectification.

Resolving these contributions requires an accurate description of the phonons in these materials. Many earlier simulations have used Tersoff-type phenomenological potentials~\cite{tersoff1989modeling,lu2017thermal}.
Their graphene and h-BN parameters were optimized mainly for the in-plane phonon dispersions~\cite{lindsay2010optimized,lindsay2011enhanced} or for the structure and phonons of h-BN~\cite{sevik2011characterization}. Their B--C and N--C parameters were fitted to energies of graphene/h-BN interfaces from quantum density functional theory (DFT)~\cite{kinaci2012thermal}. 

More recently, the emergence of machine-learned potentials wholly fitted to DFT energies and forces has dramatically shifted the paradigm of classical MD simulations. They have become fast enough for large-scale simulations~\cite{behler2007generalized,shapeev2016moment,mortazavi2020machine}. In particular, the neuroevolution potential (NEP)~\cite{fan2021neuroevolution,fan2022improving,fan2022gpumd,xu2025gpumd}, has been used to study heat transport in graphene~\cite{fan2024combining,zhou2025million}, h-BN~\cite{tang2024inplane}, vertical graphene/h-BN interfaces~\cite{liang2025probing} and lateral graphene/h-BN superlattices~\cite{tan2025coherent}.
Spectral decomposition of the heat current reveals how much heat each frequency carries and includes the effects of anharmonic scattering~\cite{saaskilahti2014role,saaskilahti2015frequency,fan2019homogeneous,gabourie2021spectral}.
At room temperature, both graphene~\cite{pop2012thermal} and h-BN~\cite{illera2017thermal} are well below their corresponding Debye temperatures. Classical MD assigns the same heat capacity to every mode and thus gives high-frequency phonons too much weight. Bose--Einstein statistics account for the weak thermal population of these bosonic modes~\cite{fan2017bimodal,azizi2017kapitza,wang2025}. Because phonons at different frequencies can favor different directions of heat flow, this weighting can have a significant impact on the MD-predicted rectification.

Here, we determine how phonons of different frequencies and polarizations contribute to thermal rectification at lateral graphene/h-BN interfaces. We train a NEP on DFT data and simulate four zigzag and three armchair junctions. Heat flow is forward when h-BN is hot and backward when graphene is hot. We obtain the interface conductance from the heat flux and the local temperature jump. We then resolve the conductance by frequency and polarization and apply the quantum correction using the local temperatures on both sides of the interface.

At a mean bath temperature of 300~K, all seven interfaces conduct heat more readily in forward flow. In-plane phonons supply about half of the quantum-corrected excess forward conductance, although reversing heat flow barely changes the overlap of their spectra. The quantum correction increases the share of the excess carried by phonons below 10~THz.
Defects at the zigzag C--N interface illustrate that the spectral overlap alone does not predict how strongly an interface rectifies. Vacancies and substitutions that create N--N or B--B bonds weaken the rectification, whereas substitutions that create neither of these bonds preserve it. When 40\% of an interfacial row is modified, however, reversing the heat flow changes the out-of-plane overlap by similar amounts for all six defect types.

\section{Computational Methods}\label{sec:method}
\subsection{Interface structures and defects}\label{sec:structures}
We study seven pristine graphene/h-BN interfaces [Fig.~\ref{Fig1}(a--g)]. Four are zigzag interfaces (Z-CB, Z-CN, Z-CBa and Z-CNa), and three are armchair interfaces (A-CB, A-CBN and A-CN). Z and A stand for zigzag and armchair, and CB and CN for the bonds across the interface. In A-CBN, C--B and C--N bonds alternate. The suffix a marks zigzag interfaces whose bonds are inclined to the heat flow.

We also study point defects, which can form during growth~\cite{sutter2012interface,song2020effect}. The name of a defect gives the interface, then the vacancy (V) or the substituting atom, and then the original atom of the site as a subscript. Thus, CN-V$_{\rm C}$ and CN-V$_{\rm N}$ are carbon and nitrogen vacancies at the C--N interface [Fig.~\ref{Fig1}(h,i)]. Similarly, CN-B$_{\rm C}$ is a boron atom on a carbon site of the C--N interface.

\subsection{Electronic-structure calculations}\label{sec:dft}
Reference energies, atomic forces, and stresses are calculated with DFT in the Vienna \textit{Ab initio} Simulation Package (VASP)~\cite{kresse1996efficient,hafner2008ab}. We use the projector augmented-wave method~\cite{PhysRevB.50.17953} and the PBE generalized-gradient approximation~\cite{perdew1996generalized}, with a plane-wave cutoff of 550~eV. All calculations are spin unpolarized. The calculations include the non-spherical contributions to the gradient corrections inside the augmentation spheres. Electronic occupations are smeared with a Gaussian of width 0.01~eV, and the self-consistency cycle is converged to $10^{-6}$~eV. The Brillouin zone is sampled on $\Gamma$-centered meshes with an in-plane $k$-point spacing of 0.20~\AA$^{-1}$ and a single point along the sheet normal. Each configuration is a single sheet in a periodic cell more than 25~\AA\ high. We evaluate it in a single-point calculation with fixed atomic positions and cell vectors.

\subsection{Dataset generation}\label{sec:dataset}
Starting from a relaxed 144-atom graphene/h-BN junction, we perform \textit{ab initio} MD at 500~K for 200 steps of 1~fs each. We fit an initial potential to the relaxed structure and ten snapshots saved at 20-step intervals. We then expand this training set by active learning~\cite{podryabinkin2017active,podryabinkin2023mlip, wang2026nepmaker}.
We use the initial potential to generate structures by classical MD between 300 and 2000~K. 
Sampling covers the $NVT$ and $NpT$ ensembles, with pressure control confined to the plane of the sheet in the $NpT$ runs.
During sampling, we flag structures for which the potential extrapolates and select a representative subset with the MaxVol algorithm~\cite{goreinov2010find}. We calculate their energies, forces, and stresses with DFT, add them to the training set, and resume sampling with the refitted potential.

The dataset covers the seven pristine interfaces, interfaces with vacancies and substitutions, and sheets of graphene and h-BN. It has 5769 configurations of 48 to 290 atoms. Of these, 5299 are graphene/h-BN heterostructures, 356 are h-BN sheets and 114 are graphene sheets.

\begin{figure*}[!t]
    \centering
    \includegraphics[width=\textwidth]{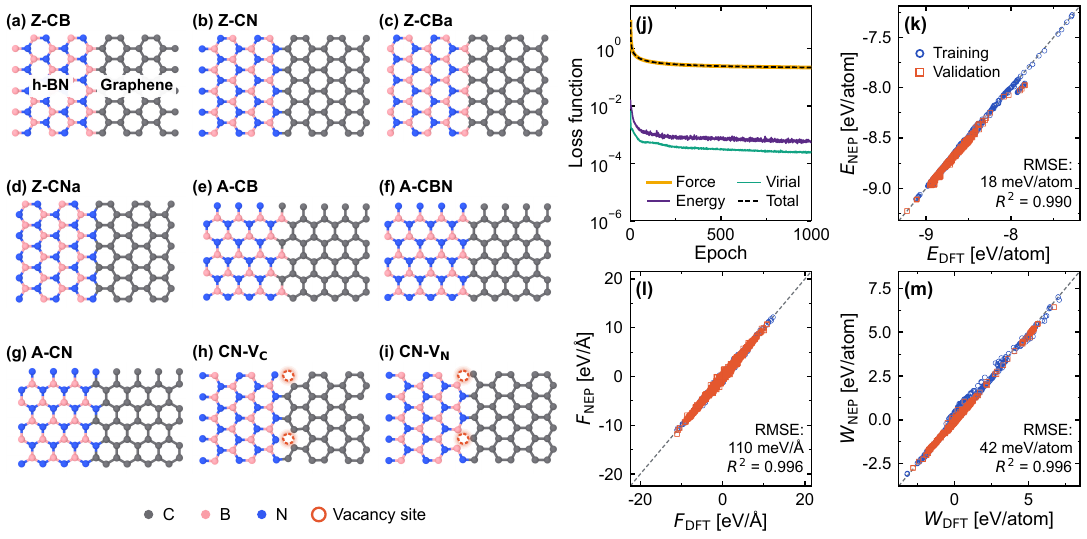}
    \caption{\textbf{Graphene/h-BN interfaces and accuracy of the neuroevolution potential.} (a--g) Top views of the seven pristine interfaces, four zigzag (a--d) and three armchair (e--g). (h, i) The zigzag C--N interface with 20\% of the interfacial C atoms (h, CN-V$_{\rm C}$) or N atoms (i, CN-V$_{\rm N}$) removed. h-BN is on the left and graphene on the right. In Z-CB and Z-CN, the interfacial C--B or C--N bonds point along the heat flow. In Z-CBa and Z-CNa, they are inclined by about 60$^\circ$. The armchair interfaces are bonded through C--B bonds (A-CB), C--N bonds (A-CN) or both in alternation (A-CBN). Carbon is gray, boron pink, and nitrogen blue; dashed rings mark the empty vacancy sites. Each panel shows a 20~\AA\ by 12~\AA\ cut from a junction that continues along the heat flow and is periodic vertically. (j) Training loss (dashed) and its energy, force, and virial contributions against the epoch. Each contribution is the corresponding mean squared error multiplied by its weight in the loss. (k--m) NEP predictions against DFT for the energy per atom (k), the force components (l), and the virial components per atom (m). Circles are the training set (5192 structures), and squares are the validation set (577 structures). Up to 20{,}000 randomly drawn points are shown per set. The root-mean-square errors (RMSEs) and $R^2$ in the panels refer to the validation set. The validation set also selects the model and is therefore not an independent test.}
    \label{Fig1}
\end{figure*}

\subsection{NEP representation and training}\label{sec:nep}
The interatomic interactions are described by a NEP~\cite{fan2021neuroevolution,fan2022gpumd}. A NEP writes the total energy as a sum of site energies. Each site energy is the output of a feed-forward neural network with one hidden layer, whose input is a descriptor of the local atomic environment. The descriptor has radial and angular components described by Chebyshev polynomials, with expansion coefficients that depend on the species of the central atom and its neighbor. We use cutoffs of 8~\AA\ for the radial and 4~\AA\ for the angular components. The radial part uses 8 radial functions, each a combination of 8 Chebyshev basis functions. The angular part uses 7 radial functions, each with 7 basis functions. The angular terms include three-body contributions up to order $l=4$ and four- and five-body contributions up to $l=2$ and $l=1$. The resulting descriptor has 50 components for each of the three species, and the hidden layer has 70 neurons. A universal screened Coulomb repulsion (ZBL)~\cite{ziegler1985stopping}, switched off smoothly between 0.6 and 1.2~\AA~\cite{liu2023large}, describes close contacts between atoms.

We train the potential with TorchNEP~\cite{wu2026torchnep}, which optimizes the NEP parameters via gradient descent with analytical gradients rather than the evolutionary algorithm used in the original implementation. The AdamW optimizer runs for 1000 epochs with batches of 16 configurations, an initial learning rate of $3\times10^{-3}$, and a weight decay of $10^{-5}$. The loss is a weighted sum of the mean squared errors for energy per atom, force components, and virial components per atom. The respective weights are 1, 20, and 0.1. We use 90\% of the configurations for training and 10\% for validation, and we keep the model with the lowest validation loss. Figure~\ref{Fig1}(j) shows the training loss. The predicted energies, forces, and virials follow the DFT values for both sets [Fig.~\ref{Fig1}(k--m)].
We also compare NEP and DFT force components for supercells containing interfacial B--B or N--N bonds, using the same DFT settings as for the training configurations (Supplementary Fig.~S1). 

\subsection{Phonons and thermal conductivity of the two sheets} \label{sec:md}
\textbf{Phonon dispersions.} We calculate the phonon dispersions and densities of states of the two monolayers with the finite-displacement method in Phonopy~\cite{togo2023implementation}. All calculations use the DFT lattice constants, 2.468~\AA\ for graphene and 2.512~\AA\ for h-BN. We fit the force constants to 30 configurations of a $7\times7\times1$ supercell with random atomic displacements of 0.01~\AA. The cell is 25~\AA\ high, so periodic images of the sheet lie beyond the NEP cutoff. Densities of states are evaluated on $q$-point meshes of $100\times100\times1$. We compare DFT, the NEP and, as a reference, the Tersoff parameterization used in earlier simulations of graphene/h-BN junctions~\cite{lu2017thermal}. This parameterization combines optimized carbon parameters~\cite{lindsay2010optimized}, boron nitride parameters fitted to the structure and phonons of h-BN~\cite{sevik2011characterization}, and B--C and N--C parameters fitted to DFT energies of graphene/h-BN interfaces~\cite{kinaci2012thermal}.

\textbf{Thermal conductivity.} We run all heat-transport simulations with the NEP in GPUMD (version 5.8)~\cite{fan2017efficient,xu2025gpumd}. The thermal conductivity $\kappa$ of each sheet follows from homogeneous nonequilibrium MD (HNEMD)~\cite{fan2019homogeneous}. The sheets measure 25~nm by 20~nm and employ periodic boundary conditions. After energy minimization with the FIRE algorithm~\cite{bitzek2006structural}, we equilibrate each sheet for 200~ps with a Nos\'e--Hoover chain thermostat~\cite{martyna1992nose}. We then apply a driving force parameter of $10^{-5}$~\AA$^{-1}$ along the transport direction for 10~ns, with a time step of 1~fs. We split $\kappa$ into the contributions of in-plane ($\kappa_{\rm in}$) and out-of-plane ($\kappa_{\rm out}$) atomic motion~\cite{fan2017thermal}. The effective thickness of each sheet is its bulk interlayer spacing, 3.35~\AA\ for graphene~\cite{pop2012thermal} and 3.33~\AA\ for h-BN~\cite{cai2019high}. We average five independent runs at each temperature from 200 to 400~K in 50~K steps.

\subsection{Molecular dynamics of heat transport across the interface}\label{sec:transport}
\textbf{Simulations.} We simulate heat flow across the interface with NEMD, using the NEP in GPUMD. The junctions are about 199~\AA\ long and 99~\AA\ wide (7360 atoms), with h-BN and graphene halves of equal length and periodic boundaries across the width. Both sheets share a lattice constant of about 2.49~\AA\ along the interface, which stretches graphene and compresses h-BN by about 0.9\% each. The outermost atomic rows at both ends are fixed. Each heat bath extends about 10--16~\AA\ from the fixed rows. After energy minimization, we equilibrate each junction for 1~ns at 300~K with a Nos\'e--Hoover chain thermostat. We then set two such thermostats, with a coupling time of 20~fs, to target temperatures of $T_0\pm\Delta T/2$ in the two baths. At a mean bath temperature $T_0=300$~K, we vary the nominal bath temperature difference $\Delta T$ from 60 to 240~K in 30~K steps. The baths act for 1~ns before a further 1~ns of production, and the time step is 0.2~fs. Heat flows forward ($+$) when h-BN is hot and backward ($-$) when graphene is hot. For each junction and $\Delta T$, we perform five independent runs per direction with different initial velocities.
For Z-CN and A-CB, we also vary $T_0$ from 200 to 400~K in 50~K steps at $\Delta T=60$~K. We equilibrate each junction at the corresponding $T_0$ before applying the temperature difference.

\textbf{Defects.} We study defects in the Z-CN junction at $\Delta T=210$~K. We randomly modify a fraction $c$ of the 40 atoms in one interfacial row, with $c=5$, 10, 20, 30 and 40\%. Either C or N atoms are removed; C atoms are replaced by B or N, or N atoms are replaced by C or B. For each defect type and fraction, we generate five independent random arrangements.

\textbf{Interface conductance.} We fit a straight line to the cumulative energy exchanged with each bath over the final 70\% of the production run. The heat current $J$ is the mean of the absolute values of the two slopes. We record the temperature profile in bins and average it over the same interval. On each side, we fit a straight line to the temperatures 10--40~\AA\ from the interface and extrapolate it to the interface. This extrapolation gives the local temperatures $T_{\rm BN}$ and $T_{\rm G}$ of the h-BN and graphene sides. The temperature jump is $\delta T=|T_{\rm BN}-T_{\rm G}|$, and the classical interface conductance is $G_{\rm cl}=J/(A\,\delta T)$. The area $A$ is the sheet width times a thickness of 3.35~\AA.

\begin{table*}[t]
\centering
\caption{\textbf{Quantities used in this work.} Forward flow ($+$) has hot h-BN and backward flow ($-$) has hot graphene. Angle brackets denote means over runs in one direction. Conductances and their rectification are quantum-corrected unless specified as classical.}
\label{tab:definitions}
\small
\begin{tabularx}{\textwidth}{@{}>{\raggedright\arraybackslash}p{0.19\textwidth}>{\raggedright\arraybackslash}X>{\raggedright\arraybackslash}X@{}}
\toprule
Symbol & Meaning & Calculation and averaging \\
\midrule
$T_0$ & Mean temperature of the two baths & Set in the simulation \\
$\Delta T$ & Nominal temperature difference between the two baths & Set in the simulation \\
$T_{\rm BN}$, $T_{\rm G}$ & Local temperatures on the h-BN and graphene sides of the interface & Extrapolated from the temperature profile of each run \\
$\delta T$ & Temperature jump at the interface & $|T_{\rm BN}-T_{\rm G}|$ in each run \\
$J$ & Heat current through the junction, always classical & From the energy exchanged with the baths in each run \\
$G$ & Interface conductance & $G=\int g(\nu)\,d\nu$ in each run. The classical value is $G_{\rm cl}=J/(A\,\delta T)$. \\
$g(\nu)$ & Spectral conductance & $g(\nu)=w(\nu)g_{\rm cl}(\nu)$ with $w(\nu)$ from Eq.~(\ref{eq:quantum}). The classical spectrum $g_{\rm cl}(\nu)$ is the spectral heat current divided by $A\,\delta T$. \\
$\eta$ & Rectification of the heat current & $J_+/J_--1$ for each pair of production runs, averaged over pairs \\
$\eta_G$ & Rectification of the interface conductance & Mean of $G_{{\rm cl},+}/G_{{\rm cl},-}-1$ over pairs for classical production runs. $\langle G_+\rangle/\langle G_-\rangle - 1$ for spectra. \\
$\Delta G$ & Excess forward conductance & $\langle G_+\rangle-\langle G_-\rangle$ \\
$S_z$, $S_{xy}$ & Overlaps of the out-of-plane and in-plane vibrational spectra of the two sides below 30~THz & Calculated for each run \\
$\Delta S_z$ & Change in the out-of-plane overlap on reversal & $S_{z,+}-S_{z,-}$ for each pair, averaged over pairs \\
\bottomrule
\end{tabularx}
\end{table*}

\subsection{Spectral analysis}\label{sec:spectral}
\textbf{Spectral conductance.} We compute the spectral heat current along the transport direction from the correlation between virial and velocity in slabs of the junction~\cite{fan2019homogeneous}. The slabs are about 12~\AA\ wide along the heat flow. At the interface, we use one thinner slab on each side, each about 4--6~\AA\ wide. Together, these two slabs give a local estimate of the spectral heat current at the interface. We resolve the spectral heat current into contributions from in-plane ($xy$) and out-of-plane ($z$) atomic motion~\cite{fan2017thermal}.
We sample the correlation function every 2~fs up to a correlation time of 2~ps and transform it up to a frequency $\nu$ of 55.7~THz. We obtain $J$, $T_{\rm BN}$, $T_{\rm G}$ and $\delta T$ from the final 70\% of the interval over which we sample each spectrum. We sum the spectra of the two slabs next to the interface and normalize their frequency integral to the heat current $J$ of the same run. Division by $A\,\delta T$ gives the classical spectral conductance $g_{\rm cl}(\nu)$, with $\int g_{\rm cl}(\nu)\,d\nu=G_{\rm cl}$.

\textbf{Overlap of the vibrational spectra.} We continue the spectral runs for 100~ps to sample the mass-weighted velocity autocorrelation function in each of the two slabs adjacent to the interface. Its Fourier transform gives the vibrational density of states of each slab. We sample the correlation every 1~fs up to a correlation time of 2~ps and normalize each spectrum $D(\nu)$ to unit area. The overlap of the h-BN and graphene spectra is
\[
S=\frac{\int D_{\rm BN}D_{\rm G}\,d\nu}{\left(\int D_{\rm BN}^2\,d\nu\int D_{\rm G}^2\,d\nu\right)^{1/2}},
\]
with all integrals taken from 0 to 30~THz. Spectra of identical shape give $S=1$. We calculate the overlap separately for out-of-plane ($S_z$) and in-plane ($S_{xy}$) motion. From backward to forward flow, the out-of-plane overlap changes by $\Delta S_z=S_{z,+}-S_{z,-}$. We calculate the overlaps for each run and average the forward-minus-backward differences over pairs.

\subsection{Quantum correction of the interface conductance}\label{sec:quantum_method}
The mean temperature of 300~K lies well below the Debye temperatures of both graphene~\cite{pop2012thermal} and h-BN~\cite{illera2017thermal}. High-frequency phonons with $h\nu \gg k_{\rm B}T$ are therefore weakly populated, where $h$ is the Planck constant and $k_{\rm B}$ is the Boltzmann constant. Classical MD assigns every mode the heat capacity $k_{\rm B}$ and thus overestimates the heat capacity of these phonons. For each run, we obtain the quantum-corrected spectral conductance $g(\nu)=w(\nu)g_{\rm cl}(\nu)$ using a weight derived from Bose--Einstein occupations~\cite{saaskilahti2016vibrational,fan2017bimodal,dong2021heat,liang2025probing}. 
For a finite temperature jump, the weight is the ratio of the quantum and classical differences in mode energy across the interface,
\begin{equation}
w(\nu)=
\frac{h\nu\,[n(\nu,T_{\rm h})-n(\nu,T_{\rm c})]}
     {k_{\rm B}(T_{\rm h}-T_{\rm c})},
\label{eq:quantum}
\end{equation}
where $n(\nu,T)=[\exp(h\nu/k_{\rm B}T)-1]^{-1}$ is the Bose--Einstein occupation. The hot and cold temperatures $T_{\rm h}$ and $T_{\rm c}$ are the higher and lower of the two local temperatures $T_{\rm BN}$ and $T_{\rm G}$ extrapolated to the interface in that run. As both temperatures approach $T$, the weight reduces to the heat-capacity ratio $x^2 e^x/(e^x-1)^2$, with $x=h\nu/(k_{\rm B}T)$. Earlier NEMD studies of interfaces apply this limiting weight at a single temperature~\cite{fan2017bimodal,dong2021heat,liang2025probing}. For comparison, we also apply it at 300~K in both directions. For harmonic transport between thermal reservoirs, Eq.~(\ref{eq:quantum}) gives the exact ratio of the quantum to the classical spectral heat current~\cite{das2012landauer}. We assume that the extrapolated temperatures describe the phonons incident on each side of the interface. The reweighting neglects how quantum occupations affect anharmonic scattering~\cite{dong2024molecular,wang2025,xu2022interfacial}. The quantum-corrected conductance and its rectification are therefore estimates.

Integrating the quantum-corrected spectrum gives the interface conductance $G=\int g(\nu)\,d\nu$ for each run. The quantum correction retains the dynamics and local temperatures of the classical trajectories.

\subsection{Rectification and averaging}\label{sec:statistics}
We pair each forward run with the backward run of the same seed. The rectification of the heat current and of the interface conductance is the relative increase from backward to forward flow,
\[
\eta=\frac{J_+-J_-}{J_-},\qquad \eta_G=\frac{G_+-G_-}{G_-}.
\]
Positive $\eta$ and $\eta_G$ indicate a higher forward heat current and interface conductance, respectively. The heat current always comes from the classical simulations.

For each pair of production runs, we calculate $\eta$ from the heat currents and the classical $\eta_G$ from the temperature jumps and heat fluxes.
For the conductance spectra, we first average the conductance in each direction and then calculate $\eta_G=\langle G_+\rangle/\langle G_-\rangle-1$. For the classical comparison, we use $G_{\rm cl}$ in the same ratio. The standard error of $\eta_G$ follows from a jackknife calculation that omits one forward--backward pair at a time.

To obtain $\eta_G$ in a frequency band, we integrate $g(\nu)$ over that band only. The excess forward conductance is $\Delta G=\langle G_+\rangle-\langle G_-\rangle$. We give the contribution of each band and polarization to it as a signed percentage of $\Delta G$.

In Sec.~\ref{sec:results}, $g(\nu)$, $G$ and $\eta_G$ denote the quantum-corrected values, and classical values are named as such. Table~\ref{tab:definitions} summarizes these quantities and how we average them.

\begin{figure}[b!]
    \centering
    \includegraphics[width=1\linewidth]{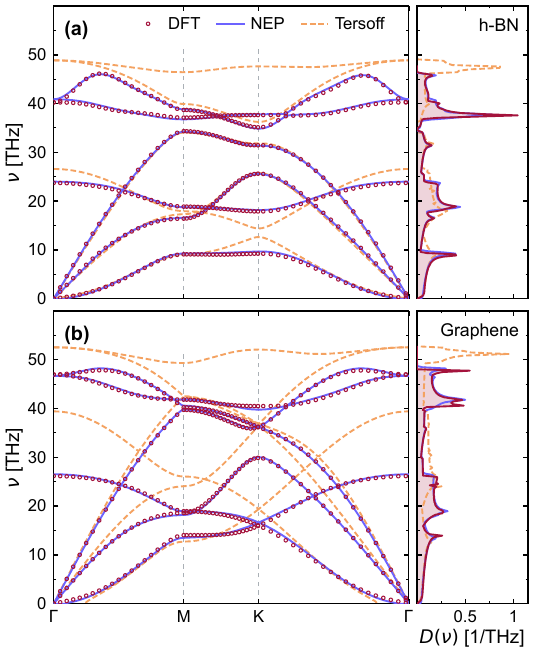}
    \caption{\textbf{Phonons of the two monolayers.} Phonon dispersion along $\Gamma$--M--K--$\Gamma$ and density of states $D(\nu)$ of (a) h-BN and (b) graphene. Circles are DFT, solid lines are the NEP, and dashed lines are the Tersoff potential. The shaded area is the DFT density of states.}
    \label{fig:phonon}
\end{figure}

\begin{figure}[b!]
\centering
\includegraphics[width=1\linewidth]{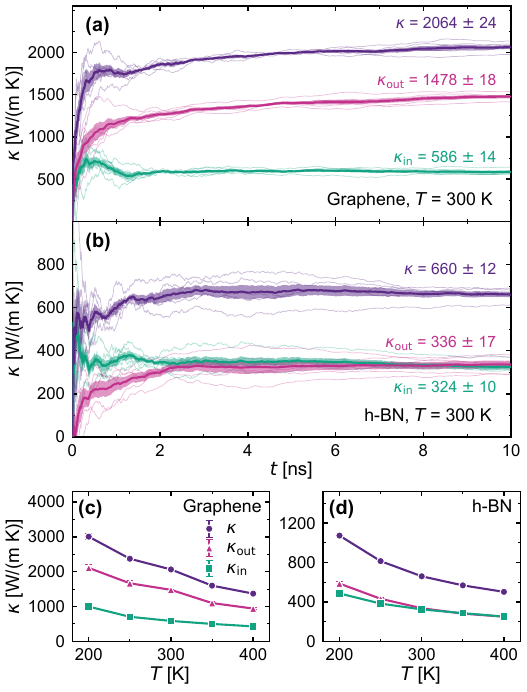}
\caption{\textbf{Classical thermal conductivity of graphene and h-BN.} (a, b) Running average of the conductivity $\kappa$ and of its out-of-plane ($\kappa_{\rm out}$) and in-plane ($\kappa_{\rm in}$) contributions against the simulation time $t$ at 300~K, for (a) graphene and (b) h-BN. Thin lines are the five independent runs, thick lines are their mean, and shading indicates the standard error. The values quoted are those at $t=10$~ns. (c, d) Temperature dependence of the three quantities for (c) graphene and (d) h-BN. Symbols are means over five runs, and error bars are the standard error. Conductivities are in W~m$^{-1}$~K$^{-1}$ and assume thicknesses of 3.35~\AA\ (graphene) and 3.33~\AA\ (h-BN).}
\label{fig:kappa}
\end{figure}

\begin{figure}[t!]
    \centering
    \includegraphics[width=1\linewidth]{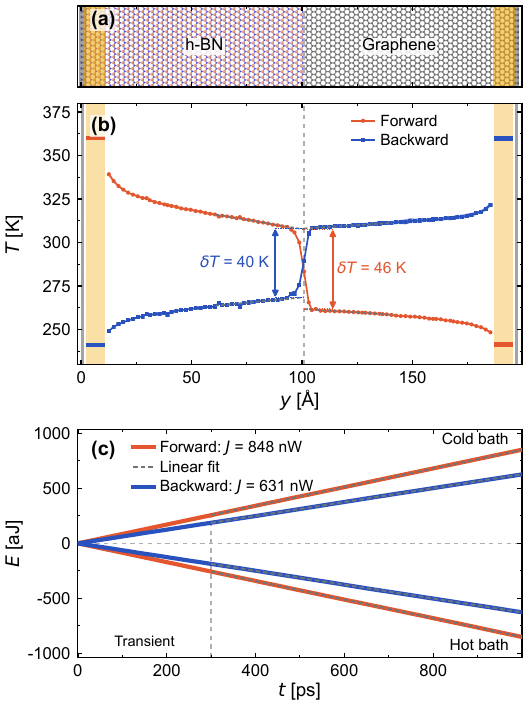}
    \caption{\textbf{Temperature profile and heat current in the Z-CN junction.} (a) The junction, with h-BN on the left and graphene on the right. The fixed atomic rows at both ends are gray and the heat baths yellow; the dashed line marks the interface. (b) Steady-state temperature profiles at $\Delta T=120$~K for forward (h-BN bath hot) and backward heat flow. Lines are means over five runs, and shading indicates the standard deviation. Short thick lines in the bath regions mark the measured bath temperatures. Dashed lines are linear fits to the temperatures 10--40~\AA\ from the interface, extrapolated to it, and arrows show the temperature jumps $\delta T$. (c) Cumulative energy exchanged with the hot and the cold bath against time, averaged over the five runs. The slopes of the linear fits after the transient give the heat current $J$.}
    \label{fig:profile}
\end{figure}

\section{Results and Discussion}\label{sec:results}
\subsection{Phonons and thermal conductivity of the two sheets}
Modeling heat flow across the interface requires an accurate description of the phonons in each sheet. The NEP reproduces the DFT phonon dispersions of both monolayers along the whole high-symmetry path, including the out-of-plane acoustic (ZA) and optical (ZO) branches (Fig.~\ref{fig:phonon}).
For comparison, Fig.~\ref{fig:phonon} shows the dispersions calculated with the Tersoff parameterization described in Sec.~\ref{sec:md}~\cite{lindsay2010optimized,sevik2011characterization,kinaci2012thermal}. This parameterization reproduces the slopes of the in-plane acoustic branches near $\Gamma$ but overestimates the frequencies of several other branches. The difference reaches several terahertz for the ZO branch of graphene and for the ZA branch of h-BN near the zone boundary. 
How these differences in phonon frequencies affect the rectification remains open.

The ZA branch extends to higher frequencies in graphene than in h-BN (Fig.~\ref{fig:phonon}). Both DFT and the NEP place its maximum near 16~THz in graphene and near 10~THz in h-BN. The lowest ZO frequency of h-BN is about 18~THz. Graphene therefore has out-of-plane vibrations between 10 and 16~THz that have no counterpart in h-BN.
In harmonic calculations, ZA phonons cross the interface only at frequencies below the top of the h-BN ZA branch~\cite{ong2015efficient,ong2016controlling}.

At 300~K, the NEP gives a classical thermal conductivity of $2064\pm24$~W~m$^{-1}$~K$^{-1}$ for graphene and $660\pm12$~W~m$^{-1}$~K$^{-1}$ for h-BN [Fig.~\ref{fig:kappa}(a,b)]. These values lie within the spread of values from experiments~\cite{ghosh2008extremely,cai2010thermal,cai2019high} and DFT calculations~\cite{fan2019ab,cepellotti2015phonon,han2023thermal,lindsay2014phonon}. For h-BN, earlier HNEMD simulations with empirical potentials give similar values~\cite{dong2018heat}. For graphene, classical simulations with the optimized Tersoff potential give about 2900~W~m$^{-1}$~K$^{-1}$ in periodic cells of similar size~\cite{fan2017thermal,fan2019homogeneous}. Two other NEP models give values on either side of ours~\cite{tan2025coherent,zhou2025million}. Supplementary Table~S1 compares these values. Force errors in machine-learned potentials can increase phonon scattering and lower the conductivity~\cite{wu2024correcting}. The potentials may also differ in how they describe anharmonic scattering. We calculate the classical interface conductance from the heat current and the local temperature jump, without using these conductivities.
Out-of-plane motion carries most of the heat in graphene and about half in h-BN. Its share is large because ZA modes scatter weakly. In a flat sheet, reflection symmetry forbids three-phonon processes that involve an odd number of out-of-plane phonons~\cite{lindsay2010flexural}. Phonon--phonon scattering is stronger in h-BN than in graphene, which lowers the conductivity of h-BN~\cite{lindsay2011enhanced}.

Both conductivities decrease between 200 and 400~K, because phonon--phonon scattering increases with temperature [Fig.~\ref{fig:kappa}(c,d)]. Their ratio changes little over this range. For two diffusive conductors in perfect thermal contact, rectification requires that the ratio of their conductivities varies with temperature~\cite{dames2009solid,go2010condition}. The nearly constant ratio therefore suggests that diffusive conduction in the two sheets alone would rectify little.

\subsection{Interface rectification}

Heat current and interface conductance in a junction can rectify differently. The current depends on the whole junction [Fig.~\ref{fig:profile}(a)]. The interface conductance relates this current to the temperature jump at the interface alone [Fig.~\ref{fig:profile}(b)]. In Z-CN at $\Delta T=120$~K, the forward current is about 34\% higher than the backward current [Fig.~\ref{fig:profile}(c)]. The larger temperature jump in forward flow limits the increase in classical interface conductance to about 16\%. For each run pair, the interface contribution to $\eta$ equals the classical $\eta_G$ times the forward resistance fraction, $\delta T_+/\Delta T$. This fraction is less than half. Most of the current rectification in this example therefore arises outside the interface, in the two sheets and at their contacts with the heat baths.

\begin{figure}[t!]
    \centering
    \includegraphics[width=1\linewidth]{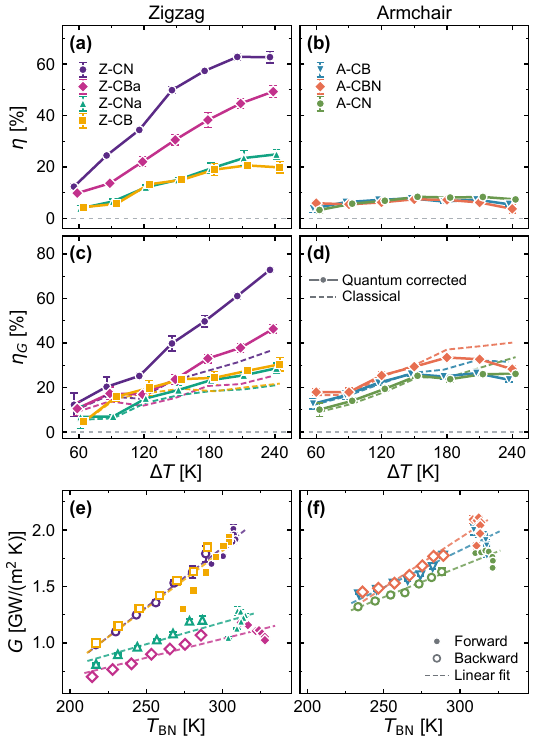}
    \caption{\textbf{Heat-current and interface rectification in pristine junctions.} (a,b) Rectification $\eta$ of the heat current in zigzag and armchair junctions. (c,d) Quantum-corrected rectification $\eta_G$ of the interface conductance. Thin dashed lines give the classical values from the same spectra. Positive values favor heat flow from h-BN to graphene. (e,f) Quantum-corrected conductance against the h-BN-side interface temperature for forward (filled) and backward (open) flow. Dashed lines in (e,f) are joint linear fits to both directions for each junction, shown as a guide to the overall $T_{\mathrm{BN}}$ trend. Horizontal offsets in (a--d) separate junctions at the same bath difference. The current ratios in (a,b) are averaged over pairs. Error bars give one standard error.}
    \label{fig:rectification}
\end{figure}

At $T_0=300$~K, all seven pristine junctions have a higher mean heat current and quantum-corrected interface conductance when h-BN is hot [Fig.~\ref{fig:rectification}(a--d)]. Earlier simulations found the same preferred direction~\cite{chen2016thermal,zhang2018interfacial,zhuang2020interface}. The quantum-corrected interface rectification $\eta_G$ generally increases with $\Delta T$ in the zigzag junctions and levels off in the armchair junctions. At the largest $\Delta T$ of the 60--240~K sweep, it ranges from 23\% in A-CB to $(73\pm1)\%$ in Z-CN. The ranking of the four zigzag interfaces follows neither the type nor the inclination of the interfacial bonds.

At the largest $\Delta T$, the heat current rectifies by only 4 to 7\% in the armchair junctions. The quantum-corrected conductance of their interfaces nevertheless rectifies by 23 to 28\%. The heat current alone therefore does not show how strongly an interface rectifies.

\subsection{Frequency and polarization}

\begin{figure*}[!tbp]
    \centering
    \includegraphics[width=\textwidth]{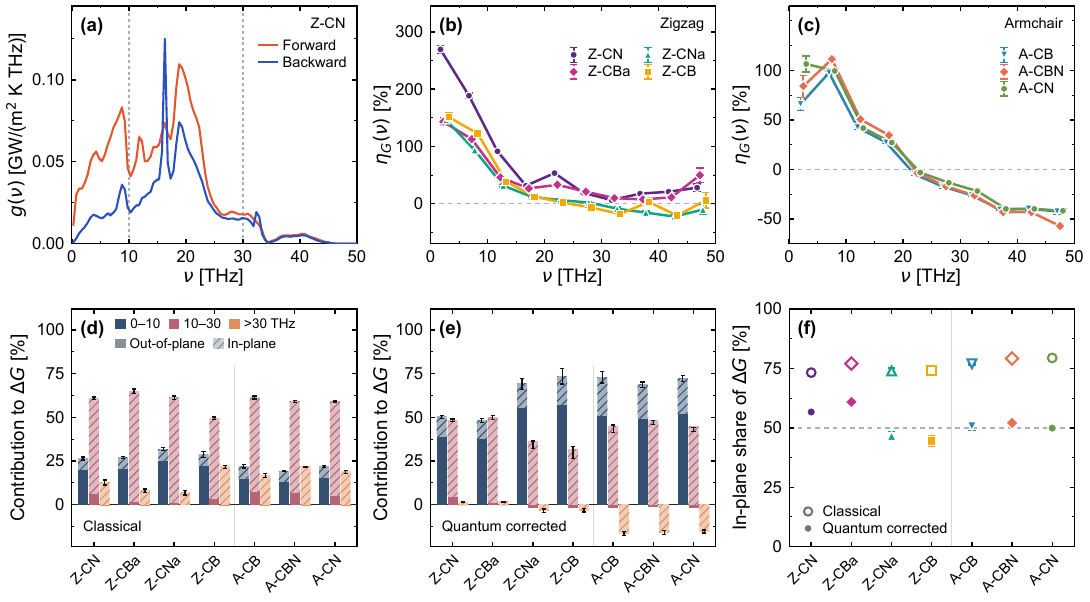}
    \caption{\textbf{Frequency and polarization dependence of interface rectification.} All panels use $\Delta T=240$~K. (a) Quantum-corrected Z-CN spectral conductance in 0.5-THz bins. Dotted lines mark 10 and 30~THz. (b,c) Quantum-corrected rectification calculated from directional conductances integrated over successive 5-THz bands. Points for different junctions are offset from the band centers. (d,e) Signed contributions of the 0--10, 10--30 and $>30$~THz bands to $\Delta G=\langle G_+\rangle-\langle G_-\rangle$, in percent of $\Delta G$, for the classical (d) and quantum-corrected (e) spectra. Solid and hatched regions give out-of-plane and in-plane contributions. The keys in (d) also apply to (e). (f) In-plane share of $\Delta G$ over the full spectrum for the classical (open symbols) and quantum-corrected (filled symbols) spectra. The dashed line marks 50\%. Shading in (a) gives one standard error. Error bars in (b--f) give paired jackknife standard errors.}
    \label{fig:spectra}
\end{figure*}

At the largest $\Delta T$, the forward conductance spectrum of Z-CN lies above the backward one almost everywhere below 30~THz [Fig.~\ref{fig:spectra}(a)]. Supplementary Fig.~S2 shows the spectra of the other six junctions. A narrow in-plane peak favors backward flow in Z-CN [Supplementary Fig.~S3(a)]. The interfaces rectify most strongly at low frequencies [Fig.~\ref{fig:spectra}(b,c)]. In all seven junctions, the rectification peaks below 10~THz and generally decreases with frequency. At the lowest frequencies, the zigzag interfaces rectify more strongly than the armchair interfaces. Above about 22~THz, the armchair interfaces conduct better in backward flow [Supplementary Fig.~S2(b,d,f)].

A frequency band can rectify strongly and still contribute little if it carries little heat. We therefore also compare how much each band adds to the excess forward conductance $\Delta G$ [Fig.~\ref{fig:spectra}(d,e)]. Phonons below 10~THz supply about half to three quarters of the quantum-corrected $\Delta G$, mainly through out-of-plane motion. Harmonic calculations likewise found that out-of-plane modes contribute to the conductance mainly at low frequencies~\cite{lu2017thermal}. The band from 10 to 30~THz supplies about a third to a half, almost entirely through in-plane motion. Above 30~THz, the contribution is negligible in the zigzag junctions and negative in the armchair junctions.

Over the full spectrum, in-plane motion supplies 44--61\% of the quantum-corrected excess forward conductance [Fig.~\ref{fig:spectra}(f)]. Its share is even larger in the classical spectra. Earlier simulations emphasized out-of-plane phonons because the in-plane spectra change little on reversal~\cite{chen2016thermal,chen2018tunable,sun2022graphene}.

\subsection{Spectral overlap}

\begin{figure*}[!tbp]
    \centering
    \includegraphics[width=\textwidth]{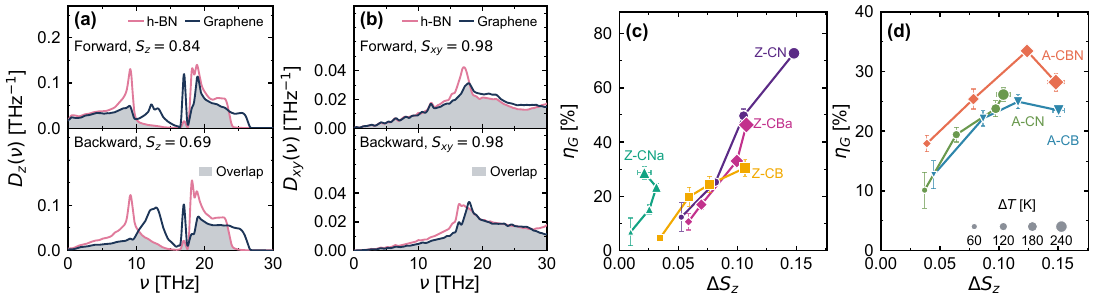}
    \caption{\textbf{Spectral overlap and interface rectification.} (a,b) Out-of-plane (a) and in-plane (b) vibrational densities of states near the Z-CN interface at $\Delta T=240$~K in forward (upper) and backward (lower) flow. Each spectrum is normalized to unit area over the full frequency range. Gray shading marks the area common to the two spectra. The reported overlap values are the normalized scalar products defined in Sec.~\ref{sec:spectral}. (c,d) Quantum-corrected rectification against the change in out-of-plane overlap below 30~THz, $\Delta S_z=S_{z,+}-S_{z,-}$, for zigzag (c) and armchair (d) junctions. Lines connect the points at $\Delta T=60$, 120, 180 and 240~K for each junction, with the colors and symbols of Fig.~\ref{fig:spectra}(b,c). The symbol size increases with $\Delta T$. Error bars give one standard error where multiple runs are available.}
    \label{fig:overlap}
\end{figure*}

Earlier simulations attributed the rectification to the overlap of the vibrational spectra on the two sides of the interface, which changes with the direction of the heat flow~\cite{chen2016thermal,chen2018tunable,zhuang2020interface}. Our out-of-plane spectra show this change [Fig.~\ref{fig:overlap}(a)]. When graphene is hot, its spectrum loses weight below 10~THz and gains weight between 10 and 15~THz, where the h-BN spectrum has little weight. In all seven junctions, the out-of-plane overlap $S_z$ is larger when h-BN is hot, in line with earlier simulations~\cite{chen2016thermal,sun2022graphene}.

The mismatch of the ZA branches offers a possible explanation for this asymmetry. Below about 10~THz, both sheets have ZA phonons, which readily cross the interface~\cite{ong2015efficient,ong2016controlling}. Between 10 and 16~THz, only graphene has out-of-plane vibrations (Fig.~\ref{fig:phonon}). They can enter h-BN only by changing their frequency or polarization, so some may be reflected when graphene is hot. The ZA phonons of hot h-BN meet no such limit, because the ZA branch of graphene covers their whole frequency range. In the harmonic limit, this mismatch prevents direct transmission between ZA modes from 10 to 16~THz in either direction. The mismatch alone therefore cannot produce rectification. Rectification also requires a response that changes on reversal, such as a change in the vibrational spectra near the interface or in the rates of anharmonic conversion. The additional weight of hot graphene between 10 and 15~THz is one such change. In backward flow, phonons below 10~THz carry a smaller fraction of the classical heat current throughout graphene (Supplementary Fig.~S4). The net current profiles alone cannot distinguish between a smaller incident flux of low-frequency phonons and stronger reflection at the interface.

In unstrained graphene at room temperature, the effective mean free paths of in-plane and ZA phonons are far longer than the 10~nm graphene segment studied here~\cite{fan2017thermal}. The long mean free paths of ZA phonons reflect their weak scattering~\cite{lindsay2010flexural,fan2019homogeneous}. Low-frequency phonons may therefore reach the interface before equilibrating locally, and their contribution to rectification may depend on the junction length. The extrapolated local temperatures also average over phonon modes that may be out of equilibrium with one another.

The overlap does not account for the contribution of in-plane motion. Below 30~THz, the in-plane spectra overlap almost equally well in both directions [Fig.~\ref{fig:overlap}(b) and Supplementary Fig.~S3(c)], although in-plane motion supplies nearly all of $\Delta G$ between 10 and 30~THz. The overlap compares the shapes of two normalized spectra. It shows which frequencies are present on both sides, but not how much heat the vibrations at these frequencies transmit.

The out-of-plane overlap does not set the size of the rectification either. At the largest $\Delta T$, Z-CB and Z-CBa have nearly the same $\Delta S_z$, yet Z-CBa rectifies more strongly than Z-CB [Fig.~\ref{fig:overlap}(c)]. In Z-CNa, the overlap hardly changes at any $\Delta T$, although $\eta_G$ rises with $\Delta T$. In A-CBN, the estimate of $\Delta S_z$ increases between the two largest $\Delta T$ shown, whereas $\eta_G$ decreases [Fig.~\ref{fig:overlap}(d)]. The change in overlap thus follows the preferred direction of the heat flow but does not predict how strongly an interface rectifies.

\subsection{Quantum correction}
The quantum correction reduces the contribution of high-frequency phonons, which are weakly populated at room temperature [Eq.~(\ref{eq:quantum})]. This shifts the excess forward conductance toward frequencies below 10~THz [Fig.~\ref{fig:spectra}(d,e)]. The share of this band increases in every junction (Supplementary Table~S2). In Z-CN and Z-CBa, the bands below 10~THz and between 10 and 30~THz then contribute almost equally. At $\Delta T=60$~K, the quantum-corrected conductance in both directions is about a third of the classical value (Supplementary Note~3). A similar reduction was reported for graphene grain boundaries~\cite{fan2017bimodal}.

The effect on rectification depends on how much the quantum correction reduces the conductance in each direction. At the largest $\Delta T$, the quantum-corrected $\eta_G$ ranges from 23 to 73\%, compared with 21 to 40\% for the classical conductance from the same spectra (Supplementary Table~S3). Low-frequency phonons account for a larger share of the conductance in forward flow than in backward flow. Applying the same 300~K weight in both directions therefore reduces the forward conductance by a smaller fraction and increases $\eta_G$ in all seven junctions. When we use the local temperatures of each run, $\eta_G$ still increases in the four zigzag junctions [Fig.~\ref{fig:rectification}(c)].

At this $\Delta T$, the quantum correction with local temperatures lowers $\eta_G$ in all three armchair junctions [Fig.~\ref{fig:rectification}(d)]. The mean of the two local temperatures is higher in backward flow than in forward flow. High-frequency phonons therefore retain more weight in backward flow, and the backward conductance falls by a smaller fraction. Using a common temperature of 300~K would give about twice the rectification (Supplementary Table~S3). The correction accounts for quantum occupations while retaining the dynamics and local temperatures of the classical trajectories. At $T_0=300$~K and the largest $\Delta T$, the interface conductance is higher in forward flow in all seven junctions with or without the correction (Supplementary Table~S3).

\subsection{Local temperatures}

The quantum-corrected conductance depends on the temperatures on both sides of the interface. Over both flow directions, it rises with the h-BN-side temperature $T_{\rm BN}$ in all seven junctions [Fig.~\ref{fig:rectification}(e,f)]. In forward flow, however, it generally decreases as $\Delta T$ increases, although $T_{\rm BN}$ stays close to 300~K. In these runs, the graphene side cools, which lowers the weight in Eq.~(\ref{eq:quantum}).

To examine how the conductance varies before quantum weighting, we fit the classical conductance to a linear function of both local temperatures at $T_0=300$~K. The fitted conductance is more sensitive to $T_{\rm BN}$ than to $T_{\rm G}$. At the largest $\Delta T$, the fit reproduces the classical $\eta_G$ of the zigzag junctions to within a few percentage points but overestimates it in A-CB and A-CBN (Supplementary Table~S4). In the armchair junctions, the two local temperatures are strongly anticorrelated, so their individual effects are difficult to separate.

In the zigzag junctions, the classical backward conductance falls as the h-BN side cools, whereas the forward conductance changes little [Supplementary Fig.~S5(a,b)]. The conductance rises with $T_{\rm BN}$ both below 10~THz and between 10 and 30~THz [Supplementary Fig.~S5(c,d)]. In-plane motion dominates the excess in the latter band. Anharmonic scattering allows phonons of different frequencies to exchange energy more readily at higher temperatures~\cite{saaskilahti2014role,roberts2011review}. Stronger scattering in h-BN than in graphene~\cite{lindsay2011enhanced} could help explain the greater sensitivity to $T_{\rm BN}$.

The rectification also depends on the mean bath temperature $T_0$. At $\Delta T=60$~K, raising $T_0$ from 200 to 400~K weakens the quantum-corrected rectification of Z-CN and A-CB [Supplementary Fig.~S6(a)]. At 400~K, the quantum-corrected conductance of Z-CN below 10~THz is nearly the same in both directions [Supplementary Fig.~S6(b)]. Phonons above 10~THz conduct better in backward flow, mainly through in-plane motion between 10 and 30~THz. The quantum-corrected $\eta_G$ of Z-CN then becomes negative, $(-7.7\pm3.0)\%$. The heat current through the junction remains higher in forward flow. At $\Delta T=60$~K, both interfaces thus rectify more strongly at lower mean bath temperatures.

\subsection{Interfacial defects}
\begin{figure}[!htb]
    \centering
    \includegraphics[width=1\linewidth]{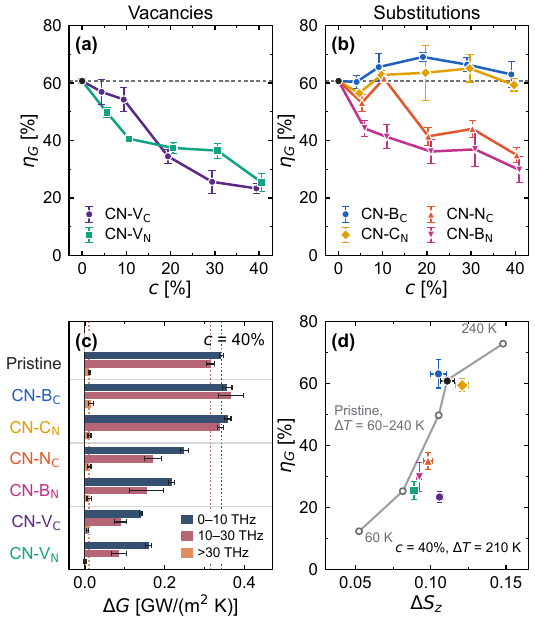}
    \caption{\textbf{Quantum-corrected interface transport in Z-CN with vacancies and substitutions.} The defect series uses a bath temperature difference of 210~K. The fraction $c$ denotes the proportion of sites randomly modified in one interfacial row, with $c=0$ for the pristine junction. CN-V$_{\rm C}$ and CN-V$_{\rm N}$ denote vacancies. CN-X$_{\rm Y}$ denotes an X atom on a Y site. (a,b) Rectification of the quantum-corrected conductance against $c$ for vacancies (a) and substitutions (b). The dashed line marks the pristine value. (c) Forward minus backward conductance in three frequency bands at $c=40$\%. Dotted lines mark the pristine values. (d) Rectification against the change in out-of-plane spectral overlap below 30~THz at $c=40$\%. Symbols identify the defects as in (a,b). The gray line traces a temperature series for pristine Z-CN from 60 to 240~K. At $\Delta T=210$~K, the gray curve and the black symbol share the same $\Delta S_z$ from the pristine reference of the defect series. We calculate $\eta_G$ for the gray curve from the temperature series and for the black symbol from the defect series. For the defect series and its pristine reference at 210~K, we calculate rectification from the mean conductance in each direction over run pairs. For each defect and concentration, the pairs use independent defect arrangements. Error bars give one standard error.}
    \label{fig:vacancy}
\end{figure}

Vacancies weaken the rectification of the Z-CN interface, whereas the effect of substitutions depends on the bonds that they create. At $\Delta T=210$~K, the quantum-corrected $\eta_G$ of the pristine interface is about 60\%. Vacancies lower this value steadily with their fraction $c$ [Fig.~\ref{fig:vacancy}(a)]. At $c=40$\%, carbon and nitrogen vacancies both lower it to less than half of the pristine value. Earlier simulations also found weaker rectification with vacancies~\cite{zhang2018interfacial}. Substitutions that create neither N--N nor B--B bonds, CN-B$_{\rm C}$ and CN-C$_{\rm N}$, keep the rectification close to that of the pristine interface at every fraction [Fig.~\ref{fig:vacancy}(b)]. Those that create N--N or B--B bonds, CN-N$_{\rm C}$ and CN-B$_{\rm N}$, also weaken it, although less than the vacancies do at $c=40$\%.

The defects that weaken the rectification act on both main frequency bands [Fig.~\ref{fig:vacancy}(c)]. In the pristine interface, the bands below 10~THz and from 10 to 30~THz contribute almost equally to $\Delta G$. At $c=40$\%, vacancies and substitutions that create N--N or B--B bonds reduce both contributions [Fig.~\ref{fig:vacancy}(c)]. The largest loss for vacancies occurs between 5 and 10~THz [Supplementary Fig.~S7(c)]. CN-B$_{\rm C}$ and CN-C$_{\rm N}$ preserve the excess in both bands [Supplementary Fig.~S7(d)].

The change in out-of-plane overlap does not show this difference [Fig.~\ref{fig:vacancy}(d)]. At $c=40$\%, $\Delta S_z$ is similar for all six defects. For example, carbon vacancies and boron atoms on carbon sites give nearly the same $\Delta S_z$, yet $\eta_G$ is about 23\% for the vacancies and 63\% for the boron atoms.

A possible explanation is how the defects disrupt the bonding across the interface. A vacancy leaves its neighbors with a missing bond, and N--N and B--B bonds occur in neither sheet. At a smooth interface, phonons at normal incidence keep their polarization~\cite{ong2015efficient}. Disorder scatters phonons into other directions and polarizations. This scattering could allow vibrations that a regular interface reflects to enter h-BN from hot graphene. Simulations of an interface between two other solids also found weaker rectification at strongly diffuse interfaces~\cite{roberts2011review}.

At $c=40\%$, substitutions that create N--N or B--B bonds lower the classical forward conductance and raise the backward conductance relative to pristine Z-CN (Supplementary Note~4). CN-B$_{\rm C}$ and CN-C$_{\rm N}$ increase both conductances by similar fractions. These substitutions shift the boundary between the sheets locally by one atomic row. Every atom keeps three bonds of the kinds found in the pristine interfaces. The NEP is less accurate for atoms at N--N and B--B bonds (Supplementary Note~1), so the size of their effect is less certain.

\section{Conclusions}\label{sec:conclusion}
In-plane phonons contribute substantially to thermal rectification at lateral graphene/h-BN interfaces. At $T_0=300$~K and the largest $\Delta T$ studied, the quantum-corrected interface conductance is 23--73\% higher for heat flow from h-BN to graphene than for the reverse direction. Over the full spectrum, in-plane phonons supply about half of this excess, even though their spectral overlap below 30~THz barely changes on reversal. Out-of-plane phonons contribute to the excess almost exclusively below 10~THz.

Under these conditions, accounting for Bose--Einstein occupations increases the share of the excess carried by low-frequency phonons in all seven junctions. The preferred direction of heat flow remains the same, but the effect on rectification depends on the interface. The quantum correction strengthens rectification in the zigzag junctions. In the armchair junctions, the warmer interface in backward flow gives high-frequency phonons more weight in that direction and weakens rectification.

The zigzag interface with C--N bonds along the heat flow (Z-CN) rectifies most strongly under these conditions. In the defect series, removing 40\% of one interfacial carbon row or replacing it with boron changes the out-of-plane overlap of Z-CN on reversal by nearly the same amount. The vacancies weaken interface rectification strongly, whereas the boron substitutions preserve it. Spectral overlap alone therefore cannot predict how strongly an interface rectifies.

At $\Delta T=60$~K, forward rectification weakens as $T_0$ rises in both Z-CN and the armchair C--B junction. At 400~K, the quantum-corrected $\eta_G$ of Z-CN is negative, whereas the heat current through the junction remains higher in forward flow. Within the range studied, low operating temperatures and few vacancies favor forward rectification in Z-CN. The preferred direction, the weakening by vacancies and the decrease with mean temperature also appear in the classical conductance.

Measuring the heat flux and the temperature jump at a single interface, with heat flowing in either direction, would test the predicted rectification.

\section*{Data Availability Statement}
The trained NEP, its DFT training data, and the data for replotting the figures are openly available at \url{https://doi.org/10.5281/zenodo.25443247} %\chg{[Arash, add link]}.

\section*{Supporting Information}
Force validation, phonon spectra, quantum corrections, fits to local temperatures, and effects of temperature, strain, and defects on interfacial heat transport (PDF)

\section*{Acknowledgments}
H.V. acknowledges support from the Deutsche Forschungsgemeinschaft (DFG) under Project No.~561963765.
A.Q. was supported by the Research Council of Norway through Grant Nos. 353919 and 361800 ``QTransMag'', and Grant No. 262633 ``QuSpin''.
T.A.-N. acknowledges support from the Research Council of Finland under Grant No.~370057.
H.V. and T.A.-N. thank the Aalto Science-IT project and CSC---IT Center for Science, Finland, for providing computational resources.
A.H. and I.A.S. gratefully acknowledge the National High Performance Computing Center (NHPCC) based in Isfahan University of Technology for providing computing facilities and time.

\begingroup

\bibliography{main}
\endgroup
\end{document}

\raggedbottom
\maketitle
\thispagestyle{empty}

%=====================================================================================================================
\suppnote{NEP validation and interfacial slab sizes}{note:nep}

\textbf{Forces at B--B and N--N bonds.}
The neuroevolution potential (NEP) predicts the forces less accurately near interfacial B--B and N--N bonds.
Neither bond occurs in the pristine interfaces.
We compare the NEP forces with single-point density functional theory (DFT) calculations for two 128-atom zigzag graphene/h-BN supercells (Fig.~\ref{fig:nep-dft-defects}).
The substitutions CB-B$_{\rm C}$ and CN-N$_{\rm C}$ create B--B and N--N bonds, respectively.
We use the same DFT settings as for the training data.

Over all atoms, the NEP forces follow the DFT values without systematic bias (Fig.~\ref{fig:nep-dft-defects}).
The root-mean-square error (RMSE) over all force components is 0.176~eV/\AA{} for the B--B supercell and 0.298~eV/\AA{} for the N--N supercell.
The corresponding error for the validation set is 0.110~eV/\AA{} [Fig.~1(l) of the main text].
The largest local errors occur in the $y$ and $z$ components at N--N bonds.
Both defect bond types remain stable during the simulations.
The larger local errors make the size of their effect on rectification less certain (Supplementary Note~\ref{note:defects}).

\begin{figure*}[t!]
    \centering
    \includegraphics[width=0.96\linewidth]{si_figures/nep_dft_defects.pdf}
    \caption{\textbf{NEP and DFT forces at interfacial B--B and N--N bonds.}
    Cartesian force components in 128-atom zigzag supercells containing (a--c) B--B bonds from CB-B$_{\rm C}$ and (d--f) N--N bonds from CN-N$_{\rm C}$.
    Symbols distinguish atoms inside the sheets, atoms in the interfacial rows and atoms forming the defect bonds.
    The dashed diagonal marks exact agreement.}
    \label{fig:nep-dft-defects}
\end{figure*}

\begin{table*}[t!]
\centering
\caption{\textbf{Comparison of the room-temperature ($\sim 300$~K) lattice thermal conductivity $\kappa$ of pristine monolayer graphene.}
Values are reported in W~m$^{-1}$~K$^{-1}$ along with the in-plane and out-of-plane decomposition ($\kappa_{\rm in}/\kappa_{\rm out}$) where available.
$^{\rm a}$Graphical estimate from the reported figure.
$^{\rm b}$Value for naturally occurring graphene.
$^{\rm c}$Reported for a sheet thickness of 3.457~\AA.
$^{\rm d}$Contribution of the ZA branch (second number) and of all other branches (first number).
$^{\rm e}$Value for isotopically pure graphene.}
\label{tab:graphene-kappa}
\footnotesize
\setlength{\tabcolsep}{6pt}
\renewcommand{\arraystretch}{1.12}
\begin{tabular}{@{}lllcc@{}}
\toprule
Study & Method & Potential / Setup & $\kappa$ (W~m$^{-1}$~K$^{-1}$) & $\kappa_{\rm in} / \kappa_{\rm out}$ \\
\midrule
\multicolumn{5}{@{}l}{\textit{MD with machine-learned potentials}} \\
This work & HNEMD & NEP (PBE) & $2064 \pm 24$ & $586 / 1478$ \\
Tan et al.\cite{tan2025coherent} & HNEMD & NEP & $2181 \pm 52$ & --- \\
Zhou et al.\cite{zhou2025million} & HNEMD & NEP (GAP-20 data) & $1654 \pm 23$ & $492 / 1162$ \\
Wu et al.\cite{wu2024correcting} & HNEMD, uncorrected & NEP (PBE) & $\sim 1850^{\rm a}$ & --- \\
Wu et al.\cite{wu2024correcting} & HNEMD, force-error corrected & NEP (PBE) & $\sim 5000^{\rm a}$ & --- \\
Wen and Tadmor\cite{wen2019hybrid} & EMD (Green--Kubo) & Hybrid NN (PBE+MBD) & $2531^{\rm c}$ & --- \\
\midrule
\multicolumn{5}{@{}l}{\textit{MD with empirical potentials}} \\
Feng et al.\cite{feng2024nontrivial} & HNEMD & Optimized Tersoff & $2795$ & $811 / 1984$ \\
Wu et al.\cite{wu2024unexpected} & HNEMD & Tersoff (optimized C--C) & $\sim 2770^{\rm a}$ & --- \\
Fan et al.\cite{fan2019homogeneous} & HNEMD & Optimized Tersoff & $2847 \pm 49$ & $815 / 2032$ \\
Fan et al.\cite{fan2017thermal} & EMD (Green--Kubo) & Optimized Tersoff & $2900 \pm 100$ & $\sim 850 / \sim 2050$ \\
Martinez Margolles and Schelling\cite{margolles2026thermal} & EMD (Green--Kubo) & Optimized Tersoff & $2370 \pm 150$ & --- \\
Manunza et al.\cite{manunza2025thermal} & AEMD, length extrap. & AIREBO & $1240 \pm 30$ & --- \\
\midrule
\multicolumn{5}{@{}l}{\textit{First-principles BTE and phonon Monte Carlo methods}} \\
Han and Ruan\cite{han2023thermal} & Exact BTE (3ph+4ph, TDEP) & DFT (PBE) & $1298^{\rm b}$ & $349 / 949^{\rm d}$ \\
Tur-Prats et al.\cite{turprats2025high} & Iterative BTE (3ph+4ph, TDEP) & DFT & $\sim 1300^{\rm a}$ & --- \\
Li et al.\cite{li2025effects} & Deviational MC (3ph+4ph, TDEP) & DFT (PBE) & $\sim 1200^{\rm a,b}$ & --- \\
Li et al.\ (2024)\cite{li2024convergent} & Exact BTE (3ph+4ph) & DFT (LDA) & $\sim 1440^{\rm a}$ & --- \\
Martinez Margolles and Schelling\cite{margolles2026thermal} & Full LBTE (3ph) & DFT  & $3348$ & --- \\
Fugallo et al.\cite{fugallo2014thermal} & Exact BTE (3ph) & DFPT & $3600^{\rm b}$ & --- \\
Kuang et al.\cite{kuang2016thermal} & Iterative BTE (3ph) & DFT (LDA) & $5450^{\rm e}$ & --- \\
\bottomrule
\end{tabular}
\end{table*}

\textbf{Monolayer graphene thermal conductivity.}
Table~\ref{tab:graphene-kappa} compares our classical HNEMD thermal conductivity of pristine monolayer graphene at 300~K with published molecular dynamics and quantum-mechanical studies.
The spread across studies reflects differences in interatomic potentials, force accuracy, higher-order phonon scattering, and quantum statistics.
Our value and its dominant out-of-plane share are consistent with previous NEP simulations and lie between four-phonon quantum-mechanical and empirical-potential predictions.

\textbf{Interfacial slabs.} We calculate the vibrational spectra of the two slabs adjacent to each pristine interface. Each slab contains 160 atoms in the zigzag junctions and 184 atoms in A-CBN. In A-CB and A-CN, the h-BN and graphene slabs contain 230 and 207 atoms, respectively.

%=====================================================================================================================
\suppnote{Frequency, polarization and overlap}{note:spectra}

Throughout these notes, $G$, $g(\nu)$ and $\eta_G$ denote quantum-corrected quantities unless we specify classical values.
Forward flow ($+$) has hot h-BN and backward flow ($-$) has hot graphene.

\textbf{Frequency.}
All seven interfaces conduct heat mainly below 10~THz and between 10 and 25~THz [Fig.~6(a) of the main text and Fig.~\ref{fig:spectra}].
Z-CN and Z-CB conduct more than Z-CBa and Z-CNa in both ranges.
In the zigzag junctions, the forward spectrum lies above the backward spectrum almost everywhere below 30~THz.
In the armchair junctions, the backward conductance is higher above about 22~THz.

Phonons below 10~THz rectify more strongly than the interface as a whole.
At $\Delta T=240$~K, the rectification below 10~THz is 109--214\% in the zigzag junctions and 85--102\% in the armchair junctions.
Over the full spectrum, it is 29--73\% and 23--28\%, respectively.

\begin{figure}[!htb]
    \centering
    \includegraphics[width=\linewidth]{si_figures/si_spectra.pdf}
    \caption{\textbf{Quantum-corrected spectral conductance of six junctions at $\Delta T=240$~K.}
    Forward and backward $g(\nu)$ in 0.5-THz bins for (a) Z-CBa, (b) A-CB, (c) Z-CNa, (d) A-CBN, (e) Z-CB and (f) A-CN.
    Figure~6(a) of the main text shows Z-CN.
    Dotted lines mark 10 and 30~THz.}
    \label{fig:spectra}
\end{figure}

\textbf{Narrow peaks in backward flow.}
In the zigzag junctions, the backward spectrum has a narrow in-plane peak at 16.3~THz in Z-CN and Z-CBa and at 16.8~THz in Z-CNa and Z-CB.
Z-CN also has a weaker peak at 32.6~THz, twice the frequency of the first peak.
Both peaks are absent from the armchair junctions.
In Z-CN, they reduce the quantum-corrected excess conductance $\Delta G=\langle G_+\rangle-\langle G_-\rangle$.

\textbf{Polarization.}
Out-of-plane motion supplies most of the excess conductance $\Delta G$ below 10~THz [Fig.~\ref{fig:polarization}(a,b)].
In-plane motion supplies nearly all of it between 10 and 30~THz.
At $\Delta T=240$~K, the in-plane share of each band's excess is 20--30\% and 91--107\%, respectively.
A share above 100\% means that the out-of-plane contribution has the opposite sign.
Over the full spectrum, in-plane motion supplies 44--61\% of the quantum-corrected excess and 73--79\% of the classical excess.

This division persists at other temperature differences.
From $\Delta T=90$ to 240~K, the in-plane share is 14--33\% below 10~THz and generally 88--107\% between 10 and 30~THz.
It reaches 122\% in Z-CNa at $\Delta T=90$~K.
At $\Delta T=60$~K, the excess in some bands is too small to reliably resolve the two polarizations.
In Z-CB, the paired jackknife standard error of the in-plane share of the excess between 10 and 30~THz reaches 107 percentage points.

\textbf{Overlap.}
Reversing the heat flow changes mainly the out-of-plane overlap [Fig.~\ref{fig:polarization}(c)].
At $\Delta T=240$~K, $\Delta S_z$ ranges from 0.02 to 0.15, whereas $|\Delta S_{xy}|$ is below 0.014.
The in-plane spectra therefore overlap almost equally well in both directions, although in-plane motion contributes strongly to rectification.
As $\Delta T$ increases from 60 to 240~K in Z-CN, the forward overlap $S_{z,+}$ rises from 0.791 to 0.841 and the backward overlap $S_{z,-}$ falls from 0.739 to 0.693. These changes contribute about equally to the increase in $\Delta S_z$.
Graphene gains out-of-plane intensity between 10 and 15~THz in backward flow, from 23\% of its spectrum at $\Delta T=60$~K to 32\% at 240~K.

We compare the overlaps below 30~THz because these frequencies supply the forward excess.
Above 30~THz, the contribution is small in the zigzag junctions and negative in the armchair junctions (Table~\ref{tab:bands}).
The strong in-plane optical peaks above 30~THz would nevertheless contribute substantially to an overlap of the full spectra.

\begin{figure}[!htb]
    \centering
    \includegraphics[width=\linewidth]{si_figures/si_polarization.pdf}
    \caption{\textbf{Polarization of the quantum-corrected excess conductance and the overlap at $\Delta T=240$~K.}
    (a,b) In-plane and out-of-plane contributions to $\Delta g(\nu)=g_+(\nu)-g_-(\nu)$ in Z-CN (a) and A-CBN (b).
    The bin width is 0.5~THz and dotted lines mark 10 and 30~THz.
    (c) Changes in the out-of-plane and in-plane overlaps, $\Delta S_z$ and $\Delta S_{xy}$, below 30~THz.
    Shading and error bars give one standard error.}
    \label{fig:polarization}
\end{figure}

\textbf{Low-frequency heat current along the junction.}
In forward flow, the share of the classical heat current below 10~THz stays near 9--13\% along all seven junctions (Fig.~\ref{fig:share}).
In backward flow, it falls from 11--13\% at the cold h-BN end to 3--4\% at the hot graphene end of the zigzag junctions.
In the armchair junctions, it falls to 6--7\% in graphene.
Hot graphene therefore carries a smaller share of the heat at low frequencies along its whole length.

\begin{figure}[!htb]
    \centering
    \includegraphics[width=\linewidth]{si_figures/si_lowfreq_share.pdf}
    \caption{\textbf{Low-frequency share of the classical heat current along the junctions.}
    Share $J_{<10}/J$ of the current below 10~THz in each slab at $\Delta T=240$~K for zigzag (a) and armchair (b) junctions.
    The interface is at zero, and h-BN lies at negative positions.
    Filled symbols and solid lines indicate forward flow.
    Open symbols and dashed lines indicate backward flow.
    Interior slabs are about 12~\AA{} wide, and those next to the interface are about 4--6~\AA{} wide.
    Error bars give one standard error.}
    \label{fig:share}
\end{figure}

%=====================================================================================================================
\suppnote{Quantum correction and temperature}{note:temperature}

\textbf{Effect of the quantum correction on the frequency bands.}
The quantum correction raises the share of the excess conductance supplied by phonons below 10~THz in all seven junctions (Table~\ref{tab:bands}).
In the classical spectra, the band between 10 and 30~THz supplies the largest share of the excess in all seven junctions.
After the quantum correction, the band below 10~THz supplies 48--73\%.
In Z-CN, the correction lowers the excess in this band only from 0.41 to 0.36~GW~m$^{-2}$~K$^{-1}$.
The total excess falls by about half, from 1.54 to 0.72~GW~m$^{-2}$~K$^{-1}$.

\begin{table}[!htb]
\centering
\caption{\textbf{Contributions of three frequency bands to the excess conductance.}
Contributions at $\Delta T=240$~K in percent of $\Delta G$, before and after the quantum correction.
The largest standard error is about 4 percentage points. Rounding can cause the percentages to sum to slightly less than 100\%.}
\label{tab:bands}
\small
\setlength{\tabcolsep}{4pt}
\begin{tabular}{lccc@{\hspace{10pt}}ccc}
\hline
 & \multicolumn{3}{c}{Classical} & \multicolumn{3}{c}{Quantum corrected} \\
Band (THz) & $<10$ & 10--30 & $>30$ & $<10$ & 10--30 & $>30$ \\
\hline
Z-CN  & 26 & 61 & 13 & 50 & 48 & 1 \\
Z-CBa & 27 & 65 & 8  & 48 & 50 & 2 \\
Z-CNa & 32 & 61 & 7  & 69 & 34 & $-3$ \\
Z-CB  & 29 & 49 & 22 & 73 & 30 & $-3$ \\
A-CB  & 22 & 61 & 17 & 73 & 43 & $-16$ \\
A-CBN & 19 & 59 & 22 & 69 & 47 & $-16$ \\
A-CN  & 22 & 59 & 19 & 72 & 43 & $-15$ \\
\hline
\end{tabular}
\end{table}

\textbf{Local interface temperatures.}
At $\Delta T=60$~K, the quantum-corrected conductance is 35--38\% of the classical conductance in all seven junctions and both directions.
At larger $\Delta T$, the effect of the correction on $\eta_G$ depends on the local interface temperatures.
At $\Delta T=240$~K, we evaluate the quantum correction in two ways (Table~\ref{tab:localT}). Using a common temperature of 300~K in both directions increases $\eta_G$ relative to the classical value in all seven junctions. Using the local temperatures increases $\eta_G$ in the four zigzag junctions and decreases it in the three armchair junctions. Both weights leave the classical dynamics unchanged, so both values are estimates. Neither sets a bound on the quantum result. The classical conductance also favors forward flow in all seven junctions.

At $\Delta T=240$~K, temperature choice matters most in the armchair junctions.
The mean of their two local temperatures is about 40~K higher in backward flow.
The warmer interface retains a larger contribution from high-frequency phonons, so the backward conductance falls by a smaller fraction than the forward conductance.
With 300~K in both directions, the rectification would be about twice as large.
In the zigzag junctions, the mean interface temperature differs by at most about 13~K between the two directions.

\begin{table}[!htb]
\centering
\caption{\textbf{Classical and quantum-corrected rectification.}
Values of $\eta_G$ at $\Delta T=240$~K from the same spectra. The last two columns give the quantum-corrected values for two temperature choices.
The local temperatures are those on the two sides of the interface in each run, as in Eq.~(1) of the main text.}
\label{tab:localT}
\small
\begin{tabular}{lccc}
\hline
Junction & Classical & Local temperatures & Common 300~K \\
\hline
Z-CN  & 36\% & 73\% & 63\% \\
Z-CBa & 25\% & 46\% & 42\% \\
Z-CNa & 21\% & 29\% & 35\% \\
Z-CB  & 22\% & 30\% & 36\% \\
A-CB  & 32\% & 23\% & 48\% \\
A-CBN & 40\% & 28\% & 59\% \\
A-CN  & 34\% & 26\% & 52\% \\
\hline
\end{tabular}
\end{table}

\textbf{Temperature difference.}
In the zigzag junctions, the classical backward conductance falls as $\Delta T$ grows, whereas the classical forward conductance changes little [Fig.~\ref{fig:conductance}(a,b)].
The classical rectification therefore increases with $\Delta T$.
The falling backward conductance accompanies the cooling of the h-BN side.
In Z-CN, this side stays within about 10~K of 300~K in forward flow and cools with $\Delta T$ in backward flow.
At $\Delta T=240$~K, reversing the heat flow changes $T_{\rm BN}$ by 55--114~K in the zigzag junctions.

For each junction, we fit the classical conductance to a linear function of the two local temperatures using the 1~ns production runs in both directions at $T_0=300$~K.
The fitted conductance depends more strongly on $T_{\rm BN}$ than on $T_{\rm G}$.
Relative to the fitted value at $T_{\rm BN}=T_{\rm G}=300$~K, the conductance rises by 0.19--0.28\% per kelvin of $T_{\rm BN}$ in the zigzag junctions and by 0.21--0.25\% in the armchair junctions.
The corresponding slope for $T_{\rm G}$ ranges from about $-0.13\%$ per kelvin to nearly zero.
At $\Delta T=240$~K, the largest difference between the fitted and simulated values of $\eta_G$ among the zigzag junctions is about 4 percentage points (Table~\ref{tab:fit}).
The fit overestimates $\eta_G$ by about 10 percentage points in A-CB and A-CBN.
In the armchair junctions, the two local temperatures are strongly anticorrelated, which makes their individual effects difficult to separate.

\begin{table}[!htb]
\centering
\caption{\textbf{Classical interface rectification from the simulations and the two-temperature fit.}
For each pair of 1~ns runs at $T_0=300$~K and $\Delta T=240$~K, we calculate $\eta_G=G_+/G_--1$ using either the simulated conductances or the conductances fitted at the local temperatures of each run.
Both columns give means over pairs. Uncertainties are standard errors of the simulated means.
We fit all seven bath temperature differences jointly.
The classical values in Table~\ref{tab:localT} instead use the ratio of mean conductances from the spectral runs.}
\label{tab:fit}
\small
\begin{tabular}{lcc}
\hline
Junction & Simulated $\eta_G$ (\%) & Fitted $\eta_G$ (\%) \\
\hline
Z-CN  & $37.7\pm1.0$ & 35.5 \\
Z-CBa & $25.5\pm1.3$ & 26.2 \\
Z-CNa & $21.6\pm0.5$ & 23.1 \\
Z-CB  & $23.0\pm1.0$ & 26.5 \\
A-CB  & $31.6\pm1.8$ & 41.1 \\
A-CBN & $40.2\pm1.0$ & 50.9 \\
A-CN  & $33.7\pm1.6$ & 37.1 \\
\hline
\end{tabular}
\end{table}

The classical conductance of the zigzag junctions rises with $T_{\rm BN}$ both below 10~THz and between 10 and 30~THz [Fig.~\ref{fig:conductance}(c,d)].
The relative increase is strongest at low frequencies.
For Z-CN, we fit each band conductance to a linear function of both local temperatures. Relative to the fitted value at 300~K, the rise per kelvin of $T_{\rm BN}$ is 0.85\% below 10~THz, 0.27\% between 10 and 30~THz and 0.13\% above 30~THz.

\begin{figure}[!htb]
    \centering
    \includegraphics[width=\linewidth]{si_figures/si_temperature.pdf}
    \caption{\textbf{Conductance of the zigzag junctions against temperature difference and local temperature.}
    (a,b) Quantum-corrected conductance (symbols and solid lines) and classical conductance (dashed lines) for forward (a) and backward (b) flow.
    The classical values come from the steady-state runs.
    Horizontal offsets separate the junctions.
    (c,d) Classical conductance below 10~THz (c) and between 10 and 30~THz (d) against $T_{\rm BN}$.
    Colors and symbol shapes are those of (a).
    Filled symbols indicate forward flow and open symbols indicate backward flow.
    Lines are linear fits to the runs in both directions.
    Symbols give means over three to five runs per direction and error bars give one standard error.}
    \label{fig:conductance}
\end{figure}

\textbf{Strain.}
The h-BN side is more corrugated in backward flow.
Flattening this side of Z-CN, however, hardly changes the classical backward conductance.
At each biaxial strain (1\% and 2\%), we analyze five backward runs at $\Delta T=240$~K.
We do not use forward runs because, under strain, they do not reach a common temperature for all atomic motions.
Within 10~\AA{} of the interface, the root-mean-square height of the h-BN atoms falls from 1.34 to below 0.09~\AA{}.
The classical backward conductance stays at 4.1--4.2~GW~m$^{-2}$~K$^{-1}$ at strains of 0, 1 and 2\%.

\textbf{Mean temperature.}
At $\Delta T=60$~K, the quantum-corrected rectification weakens as the mean bath temperature rises [Fig.~\ref{fig:sweep}(a)].
In A-CB, $\eta_G$ falls from about 34\% at 200~K to 6\% at 400~K.
In Z-CN, it changes sign and reaches $(-7.7\pm3.0)\%$ at 400~K.

At 200~K, phonons below 10~THz supply most of the excess in both junctions [Fig.~\ref{fig:sweep}(b,c)].
At 350~K, they contribute about as much as phonons between 10 and 30~THz.
In Z-CN at 400~K, this low-frequency excess nearly vanishes.
Both higher bands then favor backward flow.
Between 10 and 30~THz, in-plane motion supplies most of the backward excess.
In A-CB at 400~K, phonons below 10~THz still favor forward flow.

In both Z-CN and A-CB, raising $T_0$ from 200 to 400~K increases the classical conductance by about 70\% in forward flow and roughly doubles it in backward flow. Both increases exceed the extrapolation of the linear fit above. That fit uses only runs at $T_0=300$~K, in which the two local temperatures tend to change in opposite directions.
In Z-CN, the classical in-plane conductance between 10 and 30~THz also doubles, from 1.6 to 3.2~GW~m$^{-2}$~K$^{-1}$ when averaged over both directions.

\begin{figure}[!b]
    \centering
    \includegraphics[width=\linewidth]{si_figures/si_mean_temperature.pdf}
    \caption{\textbf{Quantum-corrected rectification against mean bath temperature at $\Delta T=60$~K.}
    (a) Rectification of Z-CN and A-CB, slightly offset for clarity.
    (b,c) Contributions of three frequency bands to the excess conductance of Z-CN (b) and A-CB (c).
    Negative values favor backward flow.
    We calculate rectification from the mean conductance in each direction and average the band contributions over the same pairs. We use five pairs per point, except for A-CB at 300~K, for which we use four.
    Error bars give jackknife standard errors in (a) and standard errors in (b,c).}
    \label{fig:sweep}
\end{figure}

%=====================================================================================================================
\suppnote{Interfacial defects}{note:defects}

\begin{figure}[!b]
    \centering
    \includegraphics[width=\linewidth]{si_figures/si_defects.pdf}
    \caption{\textbf{Conductance of Z-CN with defects at $\Delta T=210$~K.}
    (a,b) Classical conductance from 1-ns runs against the fraction $c$ of sites modified by vacancies (a) or substitutions (b) in one interfacial row.
    Filled symbols and solid lines indicate forward flow.
    Open symbols and dashed lines indicate backward flow.
    Black symbols mark the pristine junction.
    Symbols give means over five pairs of runs.
    (c,d) Quantum-corrected spectral excess $\Delta g(\nu)=g_+(\nu)-g_-(\nu)$ at $c=40\%$ in 1-THz bins.
    Colors match (a,b), and black curves show the pristine reference.
    Dotted lines mark 10 and 30~THz.
    Curves give means over pairs of runs.
    Error bars and shading give one standard error.}
    \label{fig:defects}
\end{figure}

\textbf{Conductance.}
With vacancies, the mean classical conductance of Z-CN first rises slightly and then falls as $c$ grows [Fig.~\ref{fig:defects}(a)]. Among the fractions studied, it is highest at $c=5\%$ in forward flow and at $c=10\%$ in backward flow.
Earlier simulations of graphene/h-BN interfaces also found a slight rise at low vacancy concentrations and a decrease at higher concentrations~\cite{song2020effect}.
At graphene/h-BN interfaces, misfit dislocations can localize strain~\cite{liu2016topological}, and topological defects within one sheet can increase overlap between out-of-plane spectra~\cite{wu2021semidefective}. A small number of vacancies might similarly relieve strain or increase the spectral overlap.
Vacancies could also promote energy exchange between phonons of different frequencies, as reported for Cu/Si interfaces~\cite{lu2020thermal}.
At larger fractions, vacancies remove more of the C--N bonds across the interface.
Scattering and localization of low-frequency vibrations may further reduce the conductance.

Substitutions that create N--N or B--B bonds raise the classical backward conductance at every fraction [Fig.~\ref{fig:defects}(b)].
At $c=40\%$, both substitutions lower the forward conductance relative to pristine Z-CN.
At the same fraction, CN-B$_{\rm C}$ and CN-C$_{\rm N}$ raise the forward and backward conductances by similar percentages.

Vacancies thus weaken the classical interface rectification in two ways.
At small vacancy fractions, the backward conductance rises more than the forward conductance.
At larger fractions, the forward conductance falls faster than the backward conductance.

Vacancies and substitutions that create N--N or B--B bonds also weaken the rectification of the heat current.
At $\Delta T=210$~K, removing 40\% of either interfacial row lowers $\eta$ from 63\% to about 45\%.
With substitutions, $\eta$ stays above 50\% at all fractions.

\textbf{Frequency dependence.}
In pristine Z-CN, the quantum-corrected excess conductance peaks near 8 and 19~THz [Fig.~\ref{fig:defects}(c)].
At $c=40\%$, vacancies lower both peaks, with the largest loss between 5 and 10~THz.
Substitutions that create N--N or B--B bonds also reduce the excess in each 5-THz band below 25~THz [Fig.~\ref{fig:defects}(d)].
CN-B$_{\rm C}$ and CN-C$_{\rm N}$ retain nearly the pristine excess across the spectrum.
In pristine Z-CN and all six defective structures, the backward conductance exceeds the forward conductance in narrow intervals near 16.5 and 32.5~THz.
These features correspond to the two peaks of Z-CN in Supplementary Note~\ref{note:spectra}.

\textbf{Overlap.}
All six defects increase $S_z$ in both directions at $c=40\%$.
In forward flow, $S_z$ rises from 0.81 in pristine Z-CN to 0.87--0.90 with defects.
The change $\Delta S_z$ stays between 0.09 and 0.12, although the rectification differs substantially [Fig.~8(d) of the main text].

\textbf{Spectral runs.}
For each defect type and fraction, we continue pairs of steady-state runs for 0.2~ns to sample the spectral heat current.
We use the same procedure for pristine Z-CN.
Each pair for a defective interface has a different defect arrangement.
At $c=40\%$ and for the pristine interface, we continue these runs for another 100~ps to obtain the vibrational spectra.

\renewcommand{\refname}{Supplementary References}
\bibliography{main}